# Designing an exponential EWMA chart with estimated parameter: Addressing ARL-biasedness

Nirpeksh Kumar[1]

Department of Statistics, Banaras Hindu University, India

**Abstract:**

In many situations, for example, in the high-quality processes with a very low defect/failure rate, the times to an event can be modeled by an exponential distribution. The exponentially weighted moving average (EWMA) charts are very effective statistical tool to detect small to moderate shifts in the process parameter. However, like the Shewhart exponential chart, the two-sided EWMA chart may produce signals later for some decreases in the mean time between events (MTBE) than for false alarms, which is undesirable. The problem can be more severe when the parameters are estimated, as due to uncertainty in parameter estimates, it becomes unclear whether the chart will signal later for decreases or increases in MTBE. Despite the fact, this didn't get a serious concern as it is deserved. In this paper, we propose the chart when the parameter is estimated for applications where the objective is to monitor both decreases and increases in MTBE, while giving greater importance to detecting decreases than increases. The in-control (IC) and out-of-control (OOC) performances are examined, and compared with existing plug-in chart, adjusted for satisfying an IC ARL greater than a pre-specified threshold, and based on these results, the proposed chart is recommended, as it guarantees an IC ARL greater than a pre-specified threshold while producing signals more quickly than false alarms in the case of process deterioration. A real dataset is used to illustrate the proposed chart.

## 1. Introduction

Exponentially weighted moving average (EWMA) control charts are one of the most popular memory-type control charts, which are used when the interest is to detect small to medium sizes of the shifts in the process parameters. The EWMA charts were initially developed to monitor the process mean of normally distributed quality characteristics and the process variability (Montgomery, 2009). However, they have also been implemented successfully to monitor the process which consider the times to an event/failure (TBE) as the quality characteristic (Gan, 1998, Zhang et al., 2022, Baranwal et al., 2025). The TBE charts usually presumes that the TBE data follow an exponential distribution which can be easily verified in the high-quality production process with a low event rate. Despite the high-yield processes, the TBE charts using exponential distribution are also applicable to many other areas, including monitoring of failure processes (Xie et al., 2002), inter-arrival times of consecutive explosions in coal mines (Kumar et al., 2022), time between aircraft accidents (Alevizakos et al., 2021) and hospital stay duration for male patients with traumatic brain injury (Aslam et al., 2023). However, despite the exponential distribution, authors including Haghighi and Castagliola (2015), Sparks and Hazrati-Marangaloo (2021), Xie et al. (2025) considered other distributions such as Weibull, gamma for modelling TBE data. A comprehensive discussion of the EWMA chart for monitoring TBEs is provided in Novin et al. (2026).

[1] Corresponding author. Email: nirpeksh@gmail.com

It is well established that the EWMA chart is more sensitive to detect smaller changes in the process parameters for smaller values of smoothing parameter $\lambda$. The most popular choices are $\lambda = 0.05, 0.10$ whereas when $\lambda = 1$, it reduces to well-known Shewhart-type control chart.

This paper addresses situations in which both increases and decreases in the mean time between events (MTBE) are critical to the overall quality program when the TBEs follow an exponential distribution. In this situation, two-sided control chart is used and if any charting statistic lies above the upper control limit (UCL) or below the lower control limit (LCL), it indicates the out-of-control (OOC) situation. The performance of the control chart is usually assessed in terms of average run length (ARL) which is defined as the expected number of charting statistics plotted on the control chart until an OOC signal occurs for the first time.

But it has been noticed in statistical process control (SPC) literature that the charts using charting statistics of skewed nature possess the undesirable property that the OOC ARL (denoted as $ARL_{out}$) values for some shifts are larger than the in-control (IC) ARL (denoted as $ARL_{in}$) values. This causes a delay in giving an OOC signal relative to the occurrence of a false alarm. This shows inconsistency with the idea that the chart should detect changes in the process earlier than the giving a false alarm. Such charts are referred to as ARL-biased. For such charts, the ARL function does not maximize at the IC parameter value (Knoth and Morais, 2015). The biasedness problem for the TBE control charts gained more attention and careful treatment because their $ARL_{out}$ values are larger than the $ARL_{in}$ for the shifts representing the deterioration in the process. Thus, Huang and Pascual (2011), Zhang et al., (2007), Santiago and Smith (2013), Guo and Wang (2014), Kumar (2020) have discussed the ARL-biasedness problem while considering the two-sided TBE charts.

The exponential EWMA (denoted as ExpEWMA) chart also possesses the ARL-bias property, however, its severity depends on smoothing parameter $\lambda$. It has been observed that, for the ExpEWMA control chart, the $\text{ARL}_{\text{out}}$ exceeds the $\text{ARL}_{\text{in}}$ when the MTBE parameter $\theta$ shifts from $\theta_0$ to $\theta_1$ within the interval $(\theta_B, \theta_0)$ with $0 < \theta_B < \theta_0$, equivalently, $\delta \in (\delta_B, 1)$, where $\theta_0$ is IC parameter value and $\delta = \theta_1/\theta_0$ is the magnitude of the shifts when the MTBE is shifted from $\theta_0$ to $\theta_1$. For smaller $\lambda$, the width of the interval is small, and the ARL function achieves its maximum very near to the IC state. As a result, the ExpEWMA charts are considered as *nearly* ARL-unbiased for smaller $\lambda$. Though, at first glance it seems that the biasedness is not much serious concern for the smaller $\lambda$ values, however, as $\lambda$ increases, the severity needs more attention. As we know that when $\lambda = 1$, the chart reduces to Shewhart and ExpShewhart chart has a serios concern with the ARL-bias. Knoth and Morais (2015) also discussed the ARL-biasedness property with varying $\lambda$ for the EWMA $S^2$ chart.

Table 1 reports the control limits $(h^+, h^-)$ of ExpEWMA chart when the TBE distribution is standard exponential distribution (SED) and the range of the shift parameter $\delta$ for which the $ARL_{out}$ values are larger than the $ARL_{in}$. Note that if the exponential distribution has a mean $\theta_0$, the interval in Table 1 becomes $(\delta_B\theta_0, \theta_0)$. The ARL values are calculated using Markov chain approach, explained in the subsequent sections. It is evident from Table 1 that for smaller values of $\lambda$, the $ARL_{out}$ values exceed the $ARL_{in}$ within a shorter interval $(\delta_B, 1)$. For instance, when $\lambda = 0.2$, the interval is found to be (0.9618,1). In other words, when the TBE decreases up to about 4%, the chart does not give signal faster than producing false alarms. It should be noted that the importance of this decrease may vary across different contexts and should therefore be carefully considered. Moreover, the biasedness may affect chart’s ability to detect other shift sizes outside the mentioned interval and the removal of even minor ARL bias in the ExpEWMA chart may enhance its ability to rapidly detect process deterioration relative to a chart that exhibits a small residual ARL bias. It appears that due to smaller $\lambda$ values being the more preferred choice for the EWMA chart, the biasedness problem for the ExpEWMA chart has not received significant attention.

Table 1. The control limits $(h^+, h^-)$ of the two-sided ExpEWMA chart with $ARL_{in}$ equal to $\tau_0 = 200$ and the interval of shift size in which $ARL_{out}$ is greater than the $ARL_{in}$ when the parameter is known ($\theta_0 = 1$).

| | $\lambda$ | | | |
|---|---|---|---|---|
| | 0.1 | 0.2 | 0.5 | 1.0 |
| Control limits | (0.5612,1.6747) | (0.3925,2.1807) | (0.1587,3.5939) | (0.0025,5.9915) |
| Interval | (0.9762,1) | (0.9618,1) | (0.9024,1) | (0.5000,1) |

The paper focuses on the relevant issues such as ARL-bias involved in bilateral monitoring with the use of two-sided ExpEWMA control chart. To avoid ARL-bias, one-sided charts can be used to detect shifts in either direction, however, even then it is not capable to solve the ARL-biasedness as the combined effect of both charts again results in the ARL-biasedness. Because the decreased MTBE is directly associated with poor-quality product, consequently, most of the works on EWMA TBE charts are devoted to only one-sided EWMA considering the shift in one direction of interest. But as noted by Pignatiello et al. (1995) in the context of dispersion charts, the detection of decreases in dispersion (analogous to improvement case in TBE charts) plays a crucial role in the effective implementation of any quality improvement program. Therefore, we employ a two-sided ExpEWMA chart to detect assignable causes associated with poor-quality items and, at the same time, to identify factors leading to improved product quality.

There are works in literature that considered ARL-biasedness character of EWMA charts, for example, Knoth and Morias (2015), Pascual (2010). However, under the assumption of known parameter case. When the parameter is estimated, it brings the uncertainty and the performance of the chart depends on the estimated values obtained from Phase I sample and thus the performance of the chart is unpredictable in the case U. Put it in another way, the uncertainty in parameter estimation leads to different estimated values of the parameter, resulting different control charts for different practitioners using different Phase I samples. Consequently, each control chart will have an associated RL distribution and its expected value, which depends on the estimated value of the parameter. In this context, we will refer to the RL and the associated ARL as CRL (conditional RL) and CARL (conditional ARL), respectively.

In recent years, the researchers have advocated the use of performance metrics based on the distribution of the IC CARL (denoted as $\text{CARL}_{\text{in}}$) for evaluating the control charts with estimated control limits. More recently, the exceedance probability criterion (EPC) has been recommended to properly account for the variability in $\text{CARL}_{\text{in}}$ when designing control charts. The exceedance probability is defined as $P[\text{CARL}_{\text{in}} \geq (1 - \epsilon)\tau_0]$, which represents the probability that the $\text{CARL}_{\text{in}}$ exceeds the threshold $(1 - \epsilon)\tau_0$. In contrast, an alternative existing approach designs control charts based solely on the expected value of unconditional run length (URL) distribution. However, this approach has recently been criticized by several researchers, as it fails to reflect the variability inherent in $\text{CARL}_{\text{in}}$ and may therefore lead to misleading performance assessments. This approach is typically referred to as the *unconditional* approach, while the former is known as the *conditional* approach. Under the conditional perspective, the chart is designed so that the $\text{CARL}_{\text{in}}$ exceeds a pre-specified threshold with a high probability, usually, 0.90. A detailed comparison of the two approaches, including their respective strengths and limitations, can be found in Saleh et al (2015), Jardin et al. (2020) and references therein.

For the TBE data, there is relatively limited research on the effect of estimation error on the performance of ExpEWMA control charts. Ozsan, Testik, and Weiß (2010) examined the effect of estimation on the one-sided (lower-sided) ExpEWMA chart based on the URL distribution (unconditional perspective). They concluded that for larger values of $\lambda$ and for smaller phase I sample sizes, the control chart performance becomes significantly worse than the case K when small shifts in the process parameter are concerned. Recently, Qiao (2020) studied one-sided ExpEWMA chart with optimal design based on median run length in case K and the URL distribution in case U. These studies consider the one-sided EWMA charts and consequently, there is no need to consider ARL-biasedness problem.

However, just as the IC and OOC performances are affected by the errors in parameter estimation, it is expected that the chart’s ability to detect shifts more quickly than false alarms will also be affected. For example, as an ARL-unbiased chart under case K detects OOC signals faster than false alarms for each shift. A natural curiosity arises that if a plug-in ARL-unbiased ExpEWMA or nearly ARL-unbiased ExpEWMA chart is employed, can we be confident that the estimated chart will consistently yield a lower OOC CARL (denoted as $CARL_{out}$) than the $CARL_{in}$ across all shift magnitudes. In other words, whether the estimated ExpEWMA chart is still able to detect signal more quickly than a false alarm for all shifts? If not, can we predict in which case deterioration or improvement, the chart will produce $CARL_{out}$ than $CARL_{in}$? More importantly, can the chart be designed under consideration the fact?

These questions are important as we have seen in existing literature that for the estimated control limits, nothing can be stated with certainty about the performance as the performance metrics are itself random variable, being a function of estimator. The studies have established only that the phase II IC performance of an estimated chart is drastically affected in case U, especially when the phase I sample is small. We did not find any studies which investigate the phase II performance of the two-sided ExpEWMA charts and their ability to detect signals more quickly than the false alarms in case U.

Recently, Kumar and Chakraborti (2025) found that the Shewhart exponential chart in case U does not achieve ARL-unbiasedness because of parameter uncertainty in the strict sense of case K. They designed the chart to ensure that $CARL_{out}$ not exceeding $CARL_{in}$ with a high probability, considering the deterioration case is more practical concern. Motivated with them, we extend their idea to the two-sided ExpEWMA chart which is flexible and popular in detecting signals efficiently than the Shewhart charts when the small to moderate shifts occurs.

Rest of the article is organized as follows. The two-sided ExpEWMA chart for monitoring the increase and decrease in the mean of exponential data is discussed in Section 2. Section 3 discusses the control chart in case U. The performance of the plug-in ARL-biased and ARL-unbiased EWMA chart is examined in the same section. The discussion emphasizes on the adjustments of the control limits to achieve the desired IC performance while ensuring, with high probability, that signals are produced more quickly than false alarms in the case of process deterioration. The adjustment is considered in Section 4 to keep in mind the IC performance and biasedness in case U and then the performance is assessed. An illustration is provided in Section 5. Finally, the concluding remarks are offered in Section 6.

Let us first consider the case when parameter is specified (known), i.e., case K.

## 2. Two-sided ExpEWMA chart for case K: Addressing and eliminating ARL-bias

Let $X$ be a random variable representing the time between events and assume that $X$ follows an exponential distribution with mean $\theta$, that is, $X \sim \text{Exp}(\theta)$. Further, let $X_1, X_2, \ldots$ be a sequence of independent and identically distributed TBE observations from this distribution. The probability density function (PDF), denoted as $f(x)$ and the cumulative distribution function (CDF), denoted as $F(x)$, are given by:

$$f(x) = \frac{1}{\theta}\, e^{-\frac{x}{\theta}};\ \text{ and } F(x) = 1 - e^{-\frac{x}{\theta}};\ x > 0, \theta > 0\,, \tag{1}$$

respectively. The process is said to be IC when $\theta = \theta_0$, where $\theta_0$ is the known or specified IC mean of the process. Otherwise, the process is said to be OOC when $\theta = \theta_1 = \delta\, \theta_0$ where $\theta_1$ is the OOC mean and $\delta = \frac{\theta_1}{\theta_0} \neq 1$ a constant that quantifies the amount of shift in $\theta_0$. Therefore, $\delta = 1$ corresponds the IC state of the process.

The two-sided EWMA control chart can be implemented by constructing two separate charts, each can detect in shifts in one direction (Liu et al., 2006). The upper-sided EWMA chart is employed to detect an increase in the IC mean of the process ($\delta > 1$) and is constructed by plotting the EWMA statistic

$$W_t^+ = \max\{B^+, \lambda\, X_t + (1 - \lambda)W_{t-1}^+\}\,, \tag{2}$$

against $t$ for $t = 1,2, \ldots$, where $0 < \lambda < 1$ is the smoothing parameter and $B^+ = b^+\theta_0$ is the non-negative reflecting boundary. The initial value $W_0^+ = w_0^+\theta_0$ is restricted by $B^+ \leq W_0^+ < H^+$, where $H^+ = h^+\theta_0$ is the UCL of the EWMA chart. Similarly, the lower-sided EWMA chart complements this by detecting a decrease in the process mean ($\delta < 1$) using the EWMA statistic

$$W_t^- = \min\{B^-, \lambda\, X_t + (1 - \lambda)W_{t-1}^-\}\,, \tag{3}$$

for $t = 1,2, \ldots$ , where $B^- = b^-\theta_0$ is the non-negative reflecting boundary. The initial value $W_0^- = w_0^-\theta_0$ is restricted by $H^- \leq W_0^- < B^-$, where $H^- = h^-\theta_0$ is the LCL of the EWMA chart. An OOC signal is triggered when $W_t^+ > H^+$ or $W_t^- < H^-$. By utilizing these one-sided EWMA charts, we can effectively monitor the process for any significant deviations from the IC state in both directions. We mention here that for the SED (with mean $\theta_0 = 1$, the pair of control limits is $(h^+, h^-)$ whereas the pairs of boundary conditions and the initial conditions are $(b^+, b^-)$ and $(w_0^+, w_0^-)$, respectively.

Initially, the upper- and lower-sided EWMA charts for the SED were considered with boundaries $b^+ = +\infty$ and $b^- = 0$. However, reflecting boundaries are preferable as they keep the EWMA statistic within a fixed distance from the control limits and reduce inertia near OOC states. Gan (1998) suggested $b^+ = 0.5$ and $b^- = 2.0$, which were later adopted for ExpEWMA charts by Ozsan et al. (2010) and recommended by Qiao (2020). Accordingly, we use $b^+ = 0.5$ and $b^- = 2.0$ in this study.

To obtain the ARL of the EWMA chart, researchers typically employ three approaches: (i) Integral equations; (ii) Markov chain approach; (iii) Monte-Carlo simulations. In this paper, the Markov chain approach is chosen to calculate ARL values. The transient transition probabilities required for this calculation are provided in the Appendix A. Further, a combined scheme is used to approximate the ARL when both lower- and upper-sided EWMA charts are implemented simultaneously (Gan, 1998). This approach is particularly useful when adjusting control limits for charts with skewed charting statistics.

The control limits $H^+ = h^+\theta_0$ and $H^- = h^-\theta_0$ of traditional ExpEWMA chart are obtained by first computing $h^+$ and $h^-$ for an $\text{ARL}_{\text{in}}$ equal to a specified value $\tau_0$ using Equation (A7). We refer to such a two-sided EWMA chart as equal-tails ExpEWMA chart.

To examine the ARL-biasedness issue and its further investigation, let us introduce two constants: first $\zeta$ as the multiplier, which balances the distance of lower and upper control limits from center line and second $\gamma$ to ensure that the chart achieves an $\text{ARL}_{\text{in}}$ equal to a nominal value $\tau_0$. The multiplier $\zeta$ controls the OOC situation that whether $\text{ARL}_{\text{in}}$ exceeds the $\text{ARL}_{\text{out}}$ for all shifts or in which case (i.e. improvement or deterioration) $\text{ARL}_{\text{out}}$ will exceed the $\text{ARL}_{\text{in}}$.

Let us denote the ARL as $ARL(\delta, \zeta, \gamma)$, function of $\delta, \zeta, \gamma$ for given $\tau_0$. Let us also consider the control limits of modified ExpEWMA chart with constants $\zeta$ and $\gamma$ given by

$$H_a = (H_a^+, H_a^-) = (\zeta \, h_a^+ \theta_0, \zeta \, h_a^- \theta_0) \tag{4}$$

where $h_a^+ = h_a^+(\gamma)$ and $h_a^- = h_a^-(\gamma)$ are obtained from:

$$h_a^+ = \{h^+: ARL^+(1,1,\gamma) = 2\,\gamma\tau_0\} \text{ and } h_a^- = \{h^-: ARL^-(1,1,\gamma) = 2\gamma\,\tau_0\} \tag{5}$$

The ARL functions $ARL^+(\delta,\zeta,\gamma)$ and $ARL^-(\delta,\zeta,\gamma)$ are defined in Equation (A4) of Appendix A. The overall ARL, as a function of $\delta$, $\zeta$, and $\gamma$, for given $\tau_0$ and $\lambda$, is given by

$$ARL(\delta,\zeta,\gamma) = \frac{ARL^+(\delta,\zeta,\gamma) \times ARL^-(\delta,\zeta,\gamma)}{ARL^+(\delta,\zeta,\gamma) + ARL^-(\delta,\zeta,\gamma)} \tag{6}$$

The corresponding transition probabilities can be obtained from $p_{ij}^+$ and $p_{ij}^-$ in Equations (A1)-A(2) of Appendix A by replacing $h^+$ and $h^-$ with $h_a^+$ and $h_a^-$, respectively.

For the special case when $\lambda = 1$ (indicating Shewhart chart), it can be easily demonstrated that the ARL function in Equation (6) first increases, then achieves its maximum at a specific point and finally decreases (Kumar, 2020). However, for other values of $\lambda$, the analytical demonstration becomes more intricate. Nevertheless, this behavior is verified through ARL plots for different combinations of $\lambda$ values. If we consider $L = \frac{\zeta}{\delta}$, the probabilities $p_{ij}^+$ and $p_{ij}^-$ in Equations (A1)-A(2) of Appendix A become a function of $L$ and consequently, the ARL in Equation (A3) becomes a function of $L$ for given $\gamma$. This ARL achieves it maximum at $L = L_{\max}(\gamma)$, say, which depends only on $\gamma$. Clearly, for a given value of $\delta$, the ARL function maximizes at $\zeta = \delta L_{\max}(\gamma)$, while for given value of $\zeta$, it is function of $\delta$ and maximizes at $\delta = \frac{\zeta}{L_{\max}(\gamma)}$.

We may obtain $L_{\max}(\gamma)$ for a given $\gamma$ as

$$L_{\max}(\gamma) = \left\{L: \frac{d}{dL} ARL(1, L, \gamma) = 0\right\} \tag{7}$$

Thus, it becomes evident that if $\zeta = L_{\max}(\gamma)$, the ARL function achieves its maximum at $\delta = \frac{L_{\max}(\gamma)}{L_{\max}(\gamma)} = 1$. As a result, the chart is ARL-unbiased. For $\zeta \neq L_{\max}(\gamma)$, the chart achieves it maximum $\delta \neq 1$, which results in an ARL-biased chart. Now extending Kumar and Chakraborti (2025), we have the theorem below.

**Theorem 1.** For fixed $\lambda, H_a^+, H_a^-$ or in turn, $\lambda, \zeta, \gamma$, if the chart has design constant $\zeta < L_{\max}(\gamma)$, it will result in a larger $\mathrm{ARL}_{\mathrm{out}}$ compared to $\mathrm{ARL}_{\mathrm{in}}$ for some $\delta < 1$. Conversely, when the chart has the design constant $\zeta > L_{\max}(\gamma)$, it will produce a larger $\mathrm{ARL}_{\mathrm{out}}$ compared to $\mathrm{ARL}_{\mathrm{in}}$ for some $\delta > 1$. For $\zeta = L_{\max}(\gamma)$, the $\mathrm{ARL}_{\mathrm{out}} < \mathrm{ARL}_{\mathrm{in}}$ for each $\delta \neq 1$.

The proof of this theorem is given in Appendix B.

It is evident from Theorem 1 that an ExpEWMA chart can possess only one of three properties, described below:

**Property 1.** For all $\delta < 1$, the chart satisfies $\mathrm{ARL}_{\mathrm{out}} < \mathrm{ARL}_{\mathrm{in}}$; however, for certain $\delta > 1$, the reverse may occur.

**Property 2.** For all $\delta > 1$, the chart satisfies $\mathrm{ARL}_{\mathrm{out}} < \mathrm{ARL}_{\mathrm{in}}$; however, for certain $\delta < 1$, the reverse may occur.

**Property 3.** The chart satisfies $\mathrm{ARL}_{\mathrm{out}} < \mathrm{ARL}_{\mathrm{in}}$ for all $\delta \neq 1$

Accordingly, the chart is classified as $\mathrm{ExpEWMA}_{\mathrm{Det}}$, $\mathrm{ExpEWMA}_{\mathrm{Imp}}$, or $\mathrm{ExpEWMA}_{\mathrm{Unb}}$, depending on whether it satisfies Property 1, Property 2, or Property 3.

Theorem 1 clearly states that that if $\zeta = L_{\max}(\gamma)$, the $\mathrm{ARL}_{\mathrm{out}}$ values do not exceed the $\mathrm{ARL}_{\mathrm{in}}$ value which is $\mathrm{ARL}(1, \zeta, \gamma)$. To attain $\mathrm{ARL}_{\mathrm{in}} = \tau_0$, we need to change $\gamma$ with $\zeta = L_{\max}(\gamma)$ and the resulting chart will be ARL-unbiased with $\mathrm{ARL}_{\mathrm{in}} = \tau_0$. Thus, for ARL-unbiased chart with $\mathrm{ARL}_{\mathrm{in}} = \tau_0$, we solve the following

$$\zeta = L_{\max}(\gamma) = \left\{L: \frac{d}{dL} ARL(1, L, \gamma) = 0\right\} \tag{8a}$$

$$\gamma = \{\gamma: ARL(1, \zeta, \gamma) = \tau_0\} \tag{8b}$$

simultaneously for $\zeta$ and $\gamma$. Thes conditions are equivalent to $\frac{d}{d\delta} ARL(\delta, \zeta, \gamma)|_{\delta=1} = 0$ and $ARL(\delta, \zeta, \gamma)|_{\delta=1} = \tau_0$.

To illustrate the behaviour of the chart, we consider three cases:: (i) $\zeta < L_{\max}(\gamma)$ (ii) $\zeta = L_{\max}(\gamma)$ and (iii) $\zeta > L_{\max}(\gamma)$ with $\tau_0 = 200$ and $\lambda = 0.2$.

The ARL functions of the corresponding chats are illustrated in Figure 1 for $\text{ARL}_{\text{in}} = \tau_0$. In case (i), we set $\zeta=1$ and $\gamma = 1$ yielding $\text{L}_{\text{max}} = 1.0195$. In case (ii), $\zeta = 1.0196$ and $\gamma = 0.9909$ with $\text{L}_{\text{max}} = 1.0196$. For case (iii) $\zeta = 1.1$ and $\gamma = 1.1345$, resulting in $\text{L}_{\text{max}} = 1.0191$. The first chart is traditional ARL-biased, producing $\text{ARL}_{\text{out}} > \text{ARL}_{\text{in}}$ for some $\delta<1$ ($\text{ExpEWMA}_{\text{Imp}}$), while second is ARL-unbiased ($\text{ExpEWMA}_{\text{Unb}}$) and third is ARL-biased but producing $\text{ARL}_{\text{out}} > \text{ARL}_{\text{in}}$ for some $\delta>1$ ($\text{ExpEWMA}_{\text{Det}}$).

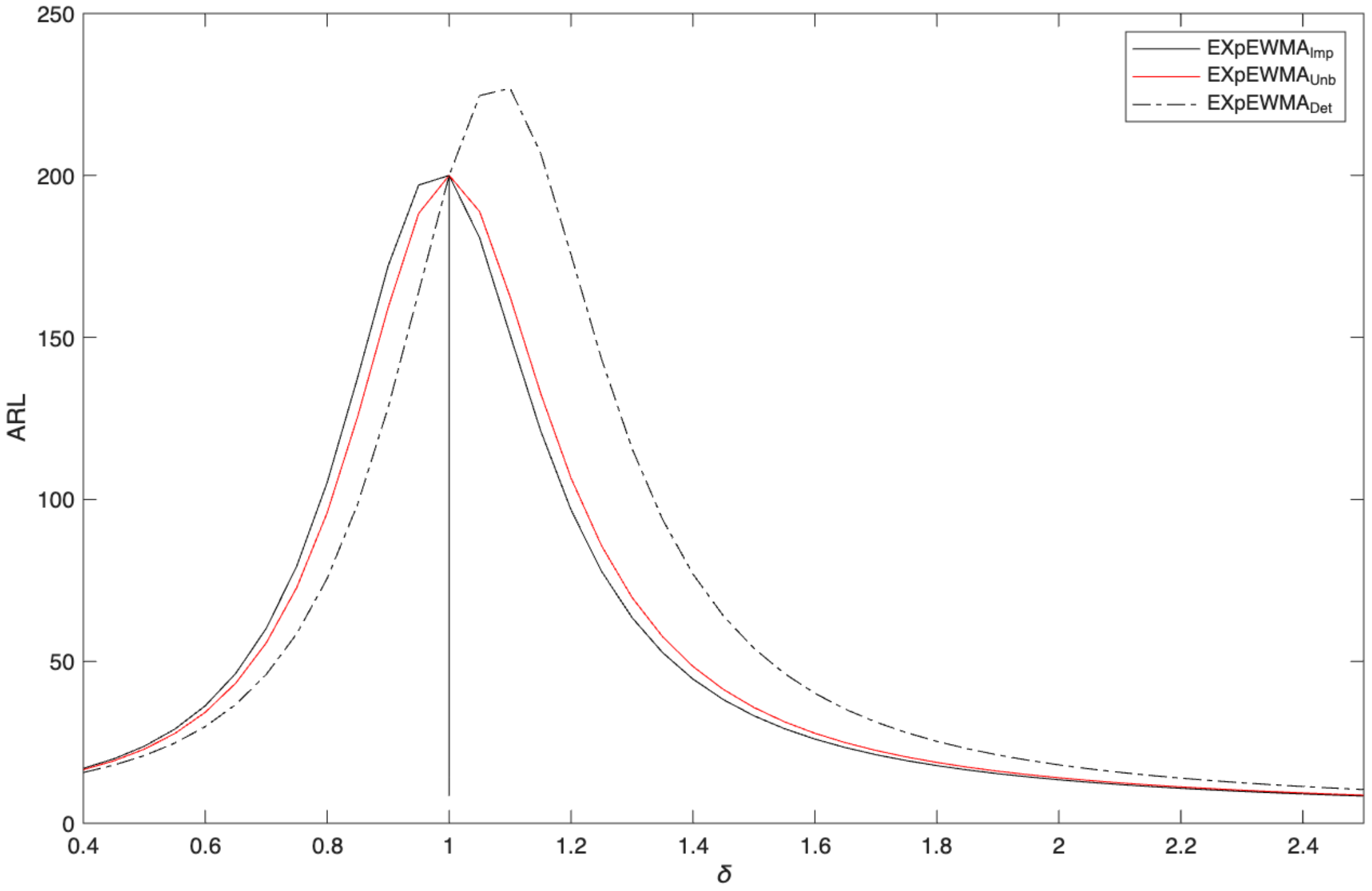

Figure 1. The ARL curves of (i) $\text{ExpEWMA}_{\text{Imp}}$ (black color, solid line) (ii) $\text{ExpEWMA}_{\text{Unb}}$ (red color and solid line) and (iii) $\text{ExpEWMA}_{\text{Det}}$ chart (black color and dashed line) for $\text{ARL}_{\text{in}} = \tau_0 = 200$.

Ideally, the $\text{EWMA}_{\text{Both}}$ is preferable due to the reason that the $\text{ARL}_{\text{out}}$ are smaller than $\text{ARL}_{\text{in}}$ as the shift sizes goes beyond $\delta=1$. Another advantage of using the ARL-unbiased chart as it aligns the most practical issue that the deterioration case is of more concern and improves the standard ExpEWMA chart’s performance in detecting deterioration in the process. For instance, when $\lambda = 0.20$ and $\delta = 0.9$, the $\text{ARL}_{\text{out}}$ for the existing ARL-biased chart is 172.10 where it is only 159.25 (about 7.5% less) for the ARL-unbiased chart (i.e., $\text{ExpEWMA}_{\text{Both}}$ chart) for $\tau_0 = 200$. As the values of $\lambda$ increases, even more significant improvement can be observed in the deterioration case. Looking at the third chart which has $\mathrm{ARL}_{\mathrm{out}}$ smaller than the $\mathrm{ARL}_{\mathrm{in}}$ for deterioration case, and smaller than the other charts. All three charts are two-sided and capable of detecting signals in both directions, but with different degrees of sensitivity to decreases and increases in MTBE.

The point follows from Figure 1 that constructing a chart possessing either one of properties (1)-(3) is possible in case K. However, in case U, as we will see in the next section, the chart holding Property (3) is not achievable, i.e., the $\mathrm{ExpEWMA}_{\mathrm{Unb}}$ is not possible. Moreover, any chart designed in case U can hold either property (1) or (2), depending on the estimated value. Consequently, the ARL behaviour of a chart satisfying either Property (1) or Property (2) can be interpreted probabilistically, and in this study we develop a chart that attains Property (1) with high probability, thereby limiting the occurrence of poor-quality products and services.

## 3. ExpEWMA chart with estimated parameter: Addressing the limitation of ARL-unbiasedness

In this section, we study the case when the parameter is unknown, and it is estimated from a phase I sample $y_1, \ldots, y_m$ of size $m$ from a stable process with mean $\theta_0$. To estimate $\theta_0$, we consider commonly used minimum variance unbiased estimator, given by $\hat{\theta}_0 = \frac{\sum_{i=1}^{m} y_i}{m}$. Let us write

$$\frac{\hat{\theta}_0}{\theta_0} = \frac{\sum_{i=1}^{m} y_i}{m\theta_0} = \frac{T}{m\theta_0} = \frac{v}{2m}$$

where $T = \sum_{i=1}^{m} y_i$ and $v = \frac{2T}{\theta_0}$. Please note that the random variable (rv) $T$ follows a gamma distribution with a shape parameter $m$ and a scale parameter $\theta_0$. As a result, rv $v$ follows a chi-square distribution with $2m$ degrees of freedom. In the context of Phase II monitoring, the control limits are often constructed by plugging the parameter estimates into the case K control limits. Let us consider the control limits in Equations (4). Consequently, for the Phase II ExpEWMA chart in case U, the estimated control limits can be expressed as follows.

$$\hat{H}_a^+ = \zeta \, h_a^+ \, \hat{\theta}_0 \text{ and } \hat{H}_a^- = \zeta h_a^- \hat{\theta}_0$$

which become random variables as they are function of $\hat{\theta}_0$. The $h_a^+$ and $h_a^-$ are already defined in Equation (5). These control limits can be re-expressed as a function of rv $\nu$ as follows.

$$\hat{H}_a{}^+ = \zeta \frac{h_a^+ \nu}{2m} \text{ and } \hat{H}_a^- = \zeta \frac{h_a^- \nu}{2m} \tag{9}$$

As already discussed, due to the uncertainty in parameter estimation, the ARL, denoted as CARL in case U, becomes random variable. Consequently, it also uncertain whether the chart will possess either of properties (1)-(2).

To set the stage, let us first consider the estimated control limits, defined in Equation (9).

Please note that conditionally on $v$, the CARL of the Phase II ExpEWMA chart can be conveniently written as

$$\text{CARL} = \text{CARL}(\delta, \zeta, \gamma, v)$$

with

$$\text{CARL}(\delta, \zeta, \gamma, v) = \frac{\text{CARL}^+(\delta,\zeta,\gamma,v) \, CARL^-(\delta,\zeta,\gamma,v)}{CARL^+(\delta,\zeta,\gamma,v) + CARL^-(\delta,\zeta,\gamma,v)} \tag{10}$$

where $\text{CARL}^+(\delta, \zeta, \gamma, v) = \nu'\left(I - \hat{Q}^+\right)^{-1} O$ and $\text{CARL}^-(\delta, \zeta, \gamma, v) = \nu'\left(I - \hat{Q}^+\right)^{-1} O$ are the CARL of the upper- and lower-sided ExpEWMA charts respectively, with control limits in Equation (9). The transient transition matrices are $\hat{Q}^+ = [\hat{p}_{ij}^+]$ and $\hat{Q}^- = [\hat{p}_{ij}^-]$. The $\hat{p}_{ij}^+$ and $\hat{p}_{ij}^-$ can be obtained from the expressions of $p_{ij}^+$ and $p_{ij}^-$, given in Appendix A by substituting $\zeta$ by $\zeta \frac{v}{2m}$. The $\text{CARL}_{\text{in}}$ can be obtained from (10) by putting $\delta = 1$. Comparing with the ARL function of case K, it can be verified that the CARL function is maximized at $\delta = \frac{v\zeta}{2mL_{\max}(\gamma)}$ for given the value of rv $v$.

Since $\mathrm{CARL}(1, L, \gamma, 1) = \mathrm{ARL}(1, L, \gamma)$, the maximization occurs at the same value of $L$ given in Equation (7). That is $L_{\max}(\gamma) = \left\{L: \frac{d}{dM}\mathrm{CARL}(1, L, \gamma, 1) = 0\right\} = \left\{L: \frac{d}{dM}\mathrm{ARL}(1, L, \gamma) = 0\right\}$. It follows from Theorem 1 that when $\frac{\zeta v}{2m} < L_{\max}(\gamma)$, the chart will be $\text{ExpEWMA}_{\text{Imp}}$. Conversely, $\frac{\zeta v}{2m} > L_{\max}(\gamma)$ will yield $\text{ExpEWMA}_{\text{Det}}$ chart. However, $v$ is a random variable, obtained from the estimated value of the parameter. As a result, the chart will be $\text{ExpEWMA}_{\text{Det}}$ with a probability $\pi = P\left[\frac{\zeta v}{2m} > L_{\max}(\gamma)\right]$. Conversely, the chart will be $\text{ExpEWMA}_{\text{Imp}}$ with a probability of $1 - \pi$. The probability $\pi$ is given by

$$\pi = P\left[\frac{\zeta v}{2m} > L_{\max}(\gamma)\right] = P\left[v > 2m\frac{L_{\max}(\gamma)}{\zeta}\right] = 1 - F_{\chi^2_{2m}}\left(2m\frac{L_{\max}(\gamma)}{\zeta}\right) \tag{11}$$

Since $P\left[v = \frac{2mL_{max}(\gamma)}{\zeta}\right] = 0$, the true ARL-unbiased chart i.e., $\text{ExpEWMA}_{\text{Unb}}$ is not possible in case U.

Thus, for given design constant, we can predict the chance of obtaining $\text{ExpEWMA}_{\text{Imp}}$ or $\text{ExpEWMA}_{\text{Det}}$ chart by computing the probability $\pi$.

In this paper, we adopt conditional perspective to design the chart based on exceedance probability. To compute the probability $\mathrm{EP} = P[\mathrm{CARL}_{\text{in}} > (1 - \varepsilon)\tau_0]$, earlier studies have recommended the bootstrap approach. See, for example, Jones and Steiner (2012) and Gandy and Kvaløy (2013). However, Diko et al. (2019) discussed the limitations of the bootstrap procedure and instead relied on simulation-based methods. In contrast, this paper employs analytical results based on the exact distribution, which are preferable to both approaches.

**Theorem 2.** For given $\lambda, \zeta, \gamma, m$, $\tau_0$ and $\delta$, the CDF of the CARL of two-sided ExpEWMA chart with control limits $\widehat{H}_a{}^+ = (\widehat{H}_a{}^+, \widehat{H}_a{}^-)$ in Equation (9) is given by

$$G(z) = 1 + F_{\chi^2_{2m}}(c_1) - F_{\chi^2_{2m}}(c_2); \; z \geq 1 \tag{12}$$

where $F_{\chi^2_{2m}}(\cdot)$ is the CDF of a chi-square distribution with $2m$ df. The constants $c_1$ and $c_2$ $(0 < c_1 \leq c_2 < \infty)$ (depends on $z$) are obtained from $\text{CARL}(\delta, \zeta, \gamma, c_1) = \text{CARL}(\delta, \zeta, \gamma, c_2) = z$.

The proof of Theorem 2 is provided in Appendix C.

With our central emphasis in this paper on the percentiles of the CARL distribution, the $100\ q$-percentile $(0 < q < 1)$, denoted as $\text{CARL}_{\text{in,q}}$, can be obtained by solving the following expression:

$$G\left(\text{CARL}_{\text{in,q}}\right) = q \tag{13}$$

The exceedance probability that the $\text{CARL}_{\text{in}}$ exceeds a threshold $(1 - \epsilon)\tau_0$ is given by

$$\text{EP} = P[\text{CARL}_{\text{in}} \geq (1 - \epsilon)\tau_0] = 1 - G\left((1 - \epsilon)\tau_0\right) \tag{14}$$

## 3.1. Performance evaluation of the plug-in phase II ARL-biased and -unbiased ExpEWMA charts

Certainly, a practitioner's skepticism regarding the performance of their chart arises due to the inherent uncertainty in parameter estimates. Thus, to have an insight for the chart’s performance with estimated control limits in terms of metrics EP and $\pi$, we calculated them for adaptive plug-in ARL-unbiased and ARL-biased ExpEWMA charts for case K with $\tau_0 = 200$ and $\lambda = 0.2$, which are reported in Table 2. The design constants are the same as those used in Section 2.

Table 2. The performance metrics EP and $\pi$ of plug-in ExpEWMA charts with different $\zeta$ and fixed $\tau_0 = 200$ $(\lambda = 0.2)$ ($\gamma$ is determined so that $\tau_0 = 200$)

| | $\zeta=1$, $\zeta > \zeta_{\max} = 1.0196$, $\gamma = 1$ | | $\zeta=1.0196$, $\zeta = \zeta_{\max}$, $\gamma = 0.9909$ | | $\zeta=1.10$, $\zeta > \zeta_{\max} = 1.0191$, $\gamma = 1.1345$ | |
|---|---|---|---|---|---|---|
| | EP | $\pi$ | EPC | $\pi$ | EPC | $\pi$ |
| 50 | 0.11 | 0.43 | 0 | 0.48 | 0.36 | 0.69 |
| 100 | 0.15 | 0.41 | 0 | 0.49 | 0.44 | 0.77 |
| 500 | 0.31 | 0.33 | 0 | 0.49 | 0.51 | 0.95 |

Table 2 clearly indicates the deviated performance from the expected one in all pathological indicators of the performance. It can be observed that the chart with $\zeta = 1$ ($\text{ExpEWMA}_{\text{Imp}}$) has larger EP than the plug-in ARL-unbiased chart, showing more confidence that the former will produce false alarms less frequently than the later. The EP for the plug-in ARL-unbiased chart is zero for each $m$ , i.e., the $\text{CARL}_{\text{in}}$ of this chart never exceed the nominal $\tau_0$, but it has higher chance than the plug-in $\text{ExpEWMA}_{\text{Imp}}$ chart that the $\text{CARL}_{\text{in}}$ will exceed the $\text{CARL}_{\text{out}}$ (in deterioration case). Looking over the chart with $\zeta > \text{L}_{\text{max}}$ ($\text{ExpEWMA}_{\text{Det}}$) the chart produces higher EPC and $\pi$ than the other chart. For example, when $m = 50$, the chart with $\zeta = 1.1 > \text{L}_{\text{max}}$ shows the chance of $\text{CARL}_{\text{in}}$ higher than $\text{CARL}_{\text{out}}$ is 0.69 while it is only 0.43 for the plug-in chart with $\zeta < L_{\text{max}}$ and 0.48 for the plug-in ARL-unbiased chart. Thus, the chart with $\zeta > L_{\text{max}}$ outperforms the other charts in terms of assuring both criteria with a higher probability. For large $m$, the performance of the chart $\zeta < L_{\text{max}}$ improves in EP, however, declines in $\pi$ values. In contrast, the chart with $\zeta > L_{\text{max}}$ outperforms with larger $m$. Table 2 suggests that neither EPC and $\pi$ nor other metrics are satisfactory. Findings based on Table 2 motivates us to adjust the control limits of ExpEWMA chart using estimated limits so that both criteria, EP and $\pi$, are achieved at the acceptable levels. Recall that the discussion indicates that a strictly ARL-unbiased ExpEWMA chart is not possible in case U when the chart is required to detect shifts in both directions more quickly than it produces false alarms. Moreover, due to the variability in the Phase I samples, there is only a probability $\pi$ of obtaining $\text{ExpEWMA}_{\text{Det}}$. Therefore, our objective is to increase this probability and obtain such a chart with high confidence.

In summary, the existing plug-in ExpEWMA chart neither provides satisfactory EP values nor desirable $\pi$ values (which approach 0 for large $m$). In contrast, the plug-in ARL-unbiased chart tends to generate a higher rate of false alarms, with $\pi$ values lying around 0.50.

However, the third chart offers a promising alternative, as appropriate adjustment of $\zeta$ and $\gamma$ can yield satisfactory EP and $\pi$ values.

## 4. **Design of $ExpEWMA_{Det}$ chart in case U**

The above discussion highlights the need for adjusting the control limits, as the plug-in ExpEWMA chart does not provide sufficient assurance that (i) false alarms will occur less frequently than expected, nor (ii) real process changes will be detected more promptly than false alarms in deterioration scenarios. The adjustment aims to achieve $CARL_{in}$ exceeding a pre-specified threshold $(1 - \epsilon)\tau_0$ with heightened confidence, while also ensuring the chart promptly detects any change faster than false alarms when the process deteriorates. Consequently, we need to obtain the constants $\zeta$ and $\gamma$ so that the following conditions are satisfied.

$$P[\text{CARL}_{\text{in}} > (1 - \epsilon)\tau_0] = p \tag{15a}$$

$$F_{\chi^2_{2m}}\left(2m\frac{L_{\max}(\gamma)}{\zeta}\right) = \pi \tag{15b}$$

where $0 < p, \pi < 1$, usually high, say, 0.90. The above equations depend on $\zeta$ and $\tau$ and can be solve numerically by using the distribution function of CARLin and $L_{\max}(\gamma)$, defined in Equation (7). Once the design constants $\zeta$ and $\gamma$ are obtained, we can construct the estimated control limits $(H_a^-, H_a^+)$ with desired properties. These constants are given in Table 3 for the designed $ExpEWMA_{Det}$ chart for different $m$ and $\lambda = 0.1, .0.2, 0.5$ and $\tau_0 = 200$, $\epsilon = 0$. The control limits and associated constants $\zeta = 1$ and $\gamma$ are also depicted in Table 3 so that traditional ARL-biased ExpEWMA chart attains $EP = 0.90$. To obtain constants for other combinations, the program in MATLAB can be used which may be available from the author on the request.

Table 3. The design constants for the proposed $ExpEWMA_{Det}$ and adjusted ARL-biased chart for $\epsilon = 0$, $p = 0.90$, $\pi = 0.90$, $m = 50$, 100, 500, $\lambda = 0.1$, 0.2, 0.5, $\tau_0 = 200$

| | | $ExpEWMA_{Det}$ | Adjusted ExpEWMA |
|---|---|---|---|
| | | $(\pi, p, \epsilon) = (0.90,0.90,0)$ | $(p, \epsilon) = (0.90,0)$ |

| $\lambda$ | $m$ | $\zeta$ | $\gamma$ | $\zeta$ | $\gamma$ |
| --- | --- | --- | --- | --- | --- |
| 0.1 | 50 | 1.2229 | 24.1004 | 1.0000 | 5.8223 |
| | 100 | 1.1530 | 6.1363 | 1.0000 | 2.5419 |
| | 500 | 1.0713 | 1.5161 | 1.0000 | 1.2157 |
| 0.2 | 50 | 1.2329 | 8.5151 | 1.0000 | 3.4852 |
| | 100 | 1.1627 | 3.4414 | 1.0000 | 1.9470 |
| | 500 | 1.0799 | 1.3316 | 1.0000 | 1.1628 |
| 0.5 | 50 | 1.2718 | 2.9739 | 1.0000 | 2.1676 |
| | 100 | 1.2001 | 1.8423 | 1.0000 | 1.5331 |
| | 500 | 1.1146 | 1.1258 | 1.0000 | 1.1313 |

Now we carry out a numerical study to evaluate the performance of the chart in IC and OOC conditions.

## 4.1. IC Performance analysis

The $\text{CARL}_{\text{in,q}}$ (the $100q$-th percentile of the $\text{CARL}_{\text{in}}$ distribution) values for various combinations of $q, m, \lambda$ are provided in Table 4 for the proposed chart which is adjusted for satisfying conditions in (15) with $\epsilon = 0$, $p = 0.90$ and $\pi = 0.90$. The performance of this chart is also compared with the plug-in ARL-biased chart, adjusted for satisfying EPC, $P[\text{CARL}_{\text{in}} > (1 - \epsilon)\tau_0] = 0.90$ with $\epsilon = 0$.

It can be observed from Table 4 that the existing plug-in ARL-biased chart shows a low confidence that the $\text{CARL}_{\text{in}} > \text{CARL}_{\text{out}}$ for shifts representing deterioration. The user will be in less confidence whether his chart is detecting deterioration quickly than the false alarm with higher $\lambda$ values and large $m$. For example, when $m = 50$, the $\pi$ is 0.46 for $\lambda = 0.1$, whereas it is 0.35 for $\lambda = 0.5$. Similarly, when $\lambda = 0.2$, the $\pi$ is 0.44 for $m = 50$, while it is only 0.33 for $m = 500$. On contrary, the proposed $\text{ExpEWMA}_{\text{Det}}$ chart shows the EPC and $\pi$ both equal to 0.90 for each $\lambda$ and $m$. This indicates that, under process improvement (i.e., increased MTBE), the adjusted existing ExpEWMA chart is more likely to yield $\text{CARL}_{\text{in}} > \text{CARL}_{\text{out}}$. In contrast, under process deterioration (i.e., decreased MTBE), the proposed chart is more likely to produce $\text{CARL}_{\text{in}} > \text{CARL}_{\text{out}}$. Thus, we recommend the proposed chart for applications where the objective is to monitor both decreases and increases in MTBE, while giving greater importance to detecting decreases than increases. The $50^{th}$ percentile of the $CARL_{in}$ of the proposed chart is much higher than the adjusted chart for smaller $\lambda$ while they get closer for large $\lambda$ and $m$ values. For example, when $\lambda = 0.1$ and $m = 50$, the $\text{CARL}_{\text{in},0.50}$ of the $ExpEWMA_{Det}$ chart is 876, whereas it is only 687 for the existing chart. The higher percentile values indicates a 50% probability that the false alarm rate will be lower than its expected value for both charts. However, larger percentile values may adversely affect the OOC performance.

Table 4. The EP, $\pi$ and $\text{CARL}_{\text{in,q}}$ values for the IC performance of the proposed $ExpEWMA_{Det}$ and adjusted ARL-biased chart for $\tau_0 = 200$, $\epsilon = 0$, $m = 50$, 100, 500, $\lambda = 0.1$, 0.2, 0.5 and for some $q$.

| | | $ExpEWMA_{Det}$ | | | Adjusted ExpEWMA | | |
| --- | --- | --- | --- | --- | --- | --- | --- |
| | | | | | | | |
| | $\lambda$ | 0.1 | 0.2 | 0.5 | 0.1 | 0.2 | 0.5 |
| 50 | EP | 0.90 | 0.90 | 0.90 | 0.90 | 0.90 | 0.90 |
| | $\pi$ | 0.90 | 0.90 | 0.90 | 0.46 | 0.44 | 0.35 |
| | 0.05 | 147.4 | 152.7 | 166.6 | 140.4 | 144.6 | 152.1 |
| | 0.1 | 200 | 200 | 200 | 200 | 200 | 200 |
| | 0.5 | 876 | 623.6 | 392.9 | 686.7 | 515.5 | 384.1 |
| | 0.9 | 4056.9 | 1583.9 | 599.4 | 1142.9 | 695.6 | 447.3 |
| | 0.95 | 4619.1 | 1685.1 | 613.2 | 1163.1 | 702.1 | 449.2 |
| 100 | EP | 0.90 | 0.90 | 0.90 | 0.90 | 0.90 | 0.90 |
| | $\pi$ | 0.90 | 0.90 | 0.90 | 0.45 | 0.42 | 0.30 |
| | 0.05 | 159.5 | 164.5 | 176.3 | 157.2 | 162.1 | 169.1 |
| | 0.1 | 200 | 200 | 200 | 200 | 200 | 200 |
| | 0.5 | 533.1 | 421.7 | 305 | 407.6 | 341.5 | 292.1 |
| | 0.9 | 1157.3 | 673.1 | 377 | 506.2 | 391.1 | 316.7 |
| | 0.95 | 1212.8 | 689.6 | 380.7 | 509.5 | 392.7 | 317.4 |
| 500 | EP | 0.90 | 0.90 | 0.90 | 0.90 | 0.90 | 0.90 |
| | $\pi$ | 0.90 | 0.90 | 0.90 | 0.40 | 0.33 | 0.13 |
| | 0.05 | 182.5 | 186.3 | 192.2 | 185.5 | 187.9 | 190.4 |
| | 0.1 | 200 | 200 | 200 | 200 | 200 | 200 |
| | 0.5 | 266.8 | 246.2 | 223.1 | 235.6 | 228.2 | 225.7 |
| | 0.9 | 302.4 | 267.6 | 232.4 | 244 | 234.5 | 233.7 |
| | 0.95 | 304 | 268.5 | 232.8 | 244.2 | 234.7 | 234 |

## 4.2. OOC performance

To compare the OOC performance, we computed the percentiles of $\text{CARL}_{\text{out}}$ for the proposed $\text{ExpEWMA}_{\text{Det}}$ chart and the plug-in ARL-biased chart, whose IC performance is reported in Table 4. Table 5 presents these percentiles $\text{CARL}_{\text{out,q}}$ for different values of $m$ and for $\delta = 0.5, 0.8, 0.9, 1.1,$ and $1.2$, 1.5, which represent 10%, 20% and 50% increase and decreases in the MTBE in both directions. It can be observed that the proposed chart outperforms the adjusted plug-in chart in detecting OOC signals in the case of process deterioration, whereas the opposite is true under process improvement. For example, when $\lambda = 0.2$ and $m = 50$, the 50th percentile of $\text{CARL}_{\text{out}}$ is 310.2 for $\delta = 0.9$ under the proposed chart, compared with 469.1 for the existing chart. In contrast, for $\delta = 1.1$, the corresponding percentile is 1016.5 for the proposed chart and 410.7 for the existing chart.

Although the proposed chart may be slower to detect signals under improvement, it provides an important safeguard against the undesirable situation in which process deterioration is detected later than false alarms. Larger percentile values of the $\text{CARL}_{\text{in}}$ tend to adversely impact the OOC performance. However, an appropriate balance between IC and OOC performance can be achieved through a suitable choice of $\epsilon$, $p$, and $\pi$, representing a compromise between the two. Table 6 presents the IC and OOC performance measures of the proposed chart for $\pi = 0.80$, $p = 0.20$, and $\epsilon = 0.10$. It can be observed from the table that a slight sacrifice in IC performance leads to a noticeable improvement in the chart’s signal detection capability. For instance, for $\lambda = 0.1$ and $m = 100$, the proposed chart yields a 50th percentile of $\text{CARL}_{\text{out}}$ for $\delta = 0.9$ equal to 231.0 when designed with $\pi = 0.90$, $p = 0.90$, and $\epsilon = 0$, whereas it reduces to 160.0 for the design with $\pi = 0.80$, $p = 0.80$, and $\epsilon = 0.10$. For $\delta = 1.1$, the 50th percentiles for the corresponding charts are 880.8 and 344.4, respectively. The IC and OOC studies reveal that while a large Phase I sample size (typically $m \geq 500$) is desirable to reduce estimation effects, the proposed chart design remains effective even when only a limited amount of Phase I data is available.. It ensures, with high probability, that the target IC performance is achieved and that maintains a higher likelihood of promptly detecting process deterioration than generating false alarms. This highlights the practical applicability and superior detection capability of the proposed chart in realistic settings.

However, the Phase I sample size can be significantly reduced at the expense of IC performance. For example, for $\lambda = 0.2$, the 50th percentile of $\text{CARL}_{\text{out}}$ for the chart with $(p, \pi, \epsilon) = (0.90,0.90,0)$ when $m = 500$ is comparable to that of the chart with $(p, \pi, \epsilon) = (0.80,0.80,0.10)$ when $m = 100$.

Table 5. The $\mathrm{CARL}_{\mathrm{out,q}}$ values for the OOC performance of the proposed $\mathrm{ExpEWMA}_{\mathrm{Det}}$ and adjusted ARL-biased chart for $\tau_0 = 200$, $\epsilon = 0, p = 0.90, \pi = 0.90$, $m = 50$, 100, 500, $\lambda = 0.1$, 0.2, 0.5 and for some $\delta$ and $q$.

| | | $\mathrm{ExpEWMA}_{\mathrm{Det}}$ | | | | | | Adjusted ExpEWMA | | | | | |
|---|---|---|---|---|---|---|---|---|---|---|---|---|---|
| | | $\lambda = 0.1$ | | | | | | | | | | | |
| | | $\delta$ | | | | | | $\delta$ | | | | | |
| $m$ | $q$ | 0.5 | 0.8 | .9 | 1.1 | 1.2 | 1.5 | 0.5 | 0.8 | .9 | 1.1 | 1.2 | 1.5 |
| 50 | 0.05 | 26.7 | 57.0 | 86.6 | 264.8 | 324.2 | 73.7 | 27.9 | 76.3 | 128.1 | 81.3 | 51.6 | 23.1 |
| | 0.1 | 27.9 | 66.4 | 108.2 | 385.5 | 501.5 | 102.9 | 29.4 | 93.8 | 169.9 | 115.5 | 68.0 | 27.2 |
| | 0.5 | 34.3 | 148.9 | 341.3 | 1835.2 | 2346.8 | 511.8 | 38.4 | 271.9 | 570.7 | 513.9 | 254.8 | 56.6 |
| | 0.9 | 48.8 | 633.7 | 2098.7 | 4595.6 | 4685.6 | 3550.2 | 61.7 | 981.0 | 1128.0 | 1123.9 | 1009.4 | 172.1 |
| | 0.95 | 56.5 | 1104.8 | 3409.6 | 4781.6 | 4805.5 | 4435.4 | 75.5 | 1114.3 | 1159.2 | 1158.1 | 1124.8 | 258.6 |
| 100 | 0.05 | 25.9 | 58.1 | 90.8 | 278.6 | 213.1 | 51.5 | 26.6 | 71.6 | 123.4 | 88.5 | 55.1 | 23.9 |
| | 0.1 | 26.7 | 65.2 | 107.2 | 362.7 | 295.4 | 62.0 | 27.7 | 82.5 | 150.5 | 113.1 | 66.9 | 26.8 |
| | 0.5 | 30.8 | 111.6 | 231.0 | 880.8 | 849.2 | 139.9 | 32.8 | 159.3 | 332.5 | 299.2 | 154.7 | 43.2 |
| | 0.9 | 37.8 | 254.8 | 675.2 | 1216.1 | 1214.7 | 416.6 | 42.0 | 378.7 | 500.1 | 497.4 | 398.2 | 80.8 |
| | 0.95 | 40.7 | 343.3 | 911.8 | 1228.8 | 1228.4 | 587.0 | 46.0 | 454.6 | 508.0 | 507.3 | 467.7 | 100.0 |
| 500 | 0.05 | 25.1 | 62.2 | 102.1 | 195.3 | 109.5 | 35.7 | 26.0 | 73.3 | 127.4 | 106.6 | 64.8 | 26.3 |
| | 0.1 | 25.5 | 65.8 | 110.6 | 216.7 | 122.0 | 38.1 | 26.5 | 78.3 | 138.6 | 118.1 | 70.8 | 27.7 |
| | 0.5 | 27.1 | 82.7 | 150.9 | 283.4 | 180.0 | 48.6 | 28.4 | 101.3 | 186.3 | 168.5 | 98.7 | 33.8 |
| | 0.9 | 29.2 | 108.8 | 210.8 | 303.8 | 253.5 | 64.1 | 30.9 | 136.3 | 232.9 | 222.5 | 140.3 | 42.2 |
| | 0.95 | 29.9 | 118.7 | 230.9 | 304.4 | 272.6 | 69.8 | 31.7 | 148.9 | 240.1 | 233.5 | 154.7 | 45.1 |
| | | $\lambda = 0.2$ | | | | | | | | | | | |
| 50 | 0.05 | 19.9 | 56.6 | 90.8 | 251.5 | 289.3 | 74.2 | 22.6 | 85.4 | 143.2 | 83.9 | 52.7 | 21.7 |
| | 0.1 | 21.2 | 67.8 | 113.9 | 339.4 | 409.4 | 102.7 | 24.5 | 106.7 | 185.5 | 117.5 | 70.2 | 26.1 |
| | 0.5 | 28.8 | 154.2 | 310.2 | 1016.5 | 1178.9 | 409.0 | 36.3 | 279.7 | 469.1 | 410.7 | 234.9 | 58.1 |
| | 0.9 | 46.6 | 495.4 | 1103.7 | 1681.1 | 1696.2 | 1481.4 | 67.1 | 648.5 | 691.8 | 688.2 | 641.7 | 168.4 |
| | 0.95 | 56.1 | 731.9 | 1450.5 | 1712.1 | 1716.0 | 1653.4 | 84.5 | 689.0 | 701.1 | 700.2 | 687.2 | 237.6 |
| 100 | 0.05 | 19.7 | 59.0 | 96.4 | 261.1 | 207.4 | 53.5 | 21.7 | 80.4 | 139.9 | 93.6 | 58.0 | 23.0 |
| | 0.1 | 20.7 | 67.4 | 113.8 | 319.9 | 271.1 | 65.1 | 23.0 | 93.9 | 167.4 | 117.9 | 71.0 | 26.3 |
| | 0.5 | 25.5 | 118.3 | 225.5 | 578.7 | 566.3 | 143.3 | 29.6 | 176.8 | 307.2 | 266.3 | 155.9 | 44.8 |
| | 0.9 | 34.0 | 244.1 | 492.5 | 690.5 | 690.1 | 352.3 | 41.8 | 336.5 | 389.0 | 385.9 | 326.4 | 85.7 |
| | 0.95 | 37.6 | 307.8 | 590.6 | 694.1 | 694.0 | 448.3 | 47.2 | 372.4 | 392.1 | 391.3 | 367.0 | 105.1 |
| 500 | 0.05 | 20.0 | 66.8 | 112.2 | 196.5 | 121.0 | 38.2 | 21.9 | 84.8 | 145.9 | 115.7 | 71.6 | 26.6 |
| | 0.1 | 20.5 | 71.2 | 121.1 | 212.4 | 133.3 | 41.1 | 22.5 | 91.0 | 156.9 | 126.9 | 78.3 | 28.3 |
| | 0.5 | 22.5 | 91.0 | 159.6 | 256.4 | 184.4 | 53.8 | 25.0 | 118.1 | 198.2 | 172.0 | 107.9 | 35.5 |
| | 0.9 | 25.1 | 119.3 | 208.2 | 268.3 | 237.7 | 72.0 | 28.2 | 154.7 | 229.6 | 215.3 | 147.6 | 45.5 |
| | 0.95 | 25.9 | 129.2 | 222.5 | 268.7 | 249.8 | 78.5 | 29.3 | 166.6 | 233.1 | 224.1 | 160.3 | 49.0 |
| | | $\lambda = 0.5$ | | | | | | | | | | | |
| 50 | 0.05 | 22.1 | 76.3 | 113.7 | 230.1 | 243.9 | 81.5 | 32.7 | 138.2 | 191.1 | 93.7 | 61.8 | 25.2 |
| | 0.1 | 24.5 | 89.4 | 135.0 | 277.5 | 305.6 | 107.7 | 36.9 | 164.8 | 229.7 | 124.1 | 80.2 | 30.8 |
| | 0.5 | 37.3 | 167.8 | 264.5 | 498.7 | 532.1 | 299.6 | 60.8 | 311.0 | 384.5 | 313.9 | 209.5 | 67.6 |
| | 0.9 | 63.5 | 347.3 | 517.7 | 612.7 | 614.7 | 584.2 | 112.7 | 440.4 | 447.1 | 443.2 | 416.8 | 164.2 |
| | 0.95 | 75.6 | 426.9 | 579.6 | 616.8 | 617.3 | 609.0 | 137.3 | 447.4 | 449.2 | 448.2 | 440.4 | 211.1 |
| 100 | 0.05 | 22.8 | 80.6 | 120.5 | 233.8 | 197.8 | 65.9 | 31.4 | 130.9 | 192.2 | 106.9 | 70.6 | 28.1 |
| | 0.1 | 24.5 | 90.4 | 136.4 | 262.9 | 235.7 | 78.9 | 34.3 | 148.0 | 215.5 | 128.8 | 84.5 | 32.4 |
| | 0.5 | 32.9 | 140.3 | 215.4 | 353.6 | 350.0 | 151.6 | 48.1 | 228.0 | 291.8 | 233.5 | 159.5 | 55.4 |
| | 0.9 | 46.7 | 226.0 | 328.8 | 381.0 | 380.9 | 274.8 | 71.6 | 306.8 | 316.6 | 311.6 | 267.1 | 99.3 |
| | 0.95 | 52.1 | 258.3 | 356.8 | 381.8 | 381.7 | 312.7 | 81.0 | 314.6 | 317.4 | 316.0 | 292.5 | 117.6 |
| 500 | 0.05 | 25.2 | 94.3 | 139.7 | 197.1 | 144.1 | 53.4 | 32.7 | 136.1 | 194.6 | 132.1 | 89.3 | 34.4 |
| | 0.1 | 26.1 | 99.4 | 147.2 | 206.0 | 154.2 | 57.3 | 34.0 | 143.4 | 202.4 | 141.8 | 96.3 | 36.7 |
| | 0.5 | 29.8 | 120.3 | 175.6 | 227.6 | 189.9 | 74.1 | 39.4 | 171.6 | 225.0 | 177.6 | 125.0 | 46.4 |
| | 0.9 | 34.4 | 145.7 | 204.4 | 232.7 | 218.9 | 96.0 | 46.3 | 200.9 | 233.6 | 210.3 | 158.7 | 59.1 |
| | 0.95 | 35.9 | 153.7 | 211.8 | 232.9 | 224.6 | 103.2 | 48.5 | 208.7 | 233.9 | 217.6 | 168.7 | 63.4 |

Table 6. The $\mathrm{CARL}_{\mathrm{in,q}}$ and $\mathrm{CARL}_{\mathrm{out,q}}$ values for the IC and OOC performance of the proposed $\mathrm{ExpEWMA}_{\mathrm{Det}}$ and adjusted ARL-biased chart for $\tau_0 = 200$, $\epsilon = 0.10, p = 0.80, \pi = 0.80$, $m = 50$, 100, 500, $\lambda = 0.1$, 0.2, 0.5 and for some $\delta$ and $q$.

| | $\lambda = 0.1$ | | | | | | | | | |
|---|---|---|---|---|---|---|---|---|---|---|
| | | | | $\delta$ | | | | | | |
| | | | | IC performance | OOC performance | | | | | |
| | $\zeta$ | $\gamma$ | $q$ | 1 | 0.5 | 0.8 | .9 | 1.1 | 1.2 | 1.5 |
| | | | | | | | | | | |
| 50 | 1.1464 | 4.4435 | 0.05 | 99.0 | 23.8 | 45.9 | 64.9 | 131.1 | 97.1 | 33.4 |
| | | | 0.1 | 126.8 | 24.8 | 52.1 | 77.9 | 176.9 | 139.1 | 41.3 |
| | | | 0.5 | 397.3 | 29.8 | 101.4 | 201.2 | 537.9 | 509.0 | 111.3 |
| | | | 0.9 | 852.5 | 40.3 | 337.9 | 716.8 | 873.0 | 871.0 | 477.4 |
| | | | 0.95 | 882.4 | 45.6 | 518.6 | 837.9 | 887.7 | 887.3 | 688.8 |
| 100 | 1.1032 | 2.1101 | 0.05 | 115.6 | 23.6 | 48.8 | 71.8 | 141.1 | 86.2 | 31.0 |
| | | | 0.1 | 139.9 | 24.4 | 53.9 | 82.9 | 177.1 | 109.7 | 35.6 |
| | | | 0.5 | 293.7 | 27.8 | 85.8 | 160.0 | 344.4 | 274.7 | 63.7 |
| | | | 0.9 | 416.8 | 33.4 | 173.9 | 353.1 | 420.5 | 415.8 | 138.2 |
| | | | 0.95 | 422.1 | 35.6 | 222.4 | 399.3 | 423.1 | 421.8 | 178.0 |
| 500 | 1.0515 | 1.0701 | 0.05 | 153.9 | 24.1 | 57.7 | 91.9 | 131.9 | 79.3 | 29.7 |
| | | | 0.1 | 165.7 | 24.5 | 60.9 | 99.0 | 145.1 | 87.1 | 31.4 |
| | | | 0.5 | 202.6 | 26.1 | 75.5 | 131.0 | 192.0 | 122.5 | 39.0 |
| | | | 0.9 | 214.6 | 28.0 | 97.5 | 173.3 | 213.8 | 168.3 | 49.7 |
| | | | 0.95 | 214.9 | 28.6 | 105.6 | 185.6 | 214.7 | 181.4 | 53.6 |
| | $\lambda = 0.2$ | | | | | | | | | |
| 50 | 1.1562 | 2.7091 | 0.05 | 104.2 | 17.6 | 44.1 | 66.7 | 135.6 | 101.9 | 33.5 |
| | | | 0.1 | 131.9 | 18.6 | 51.6 | 81.5 | 176.7 | 142.4 | 42.3 |
| | | | 0.5 | 332.5 | 24.4 | 106.6 | 197.7 | 407.2 | 392.8 | 116.0 |
| | | | 0.9 | 534.0 | 37.2 | 296.2 | 484.9 | 540.8 | 540.2 | 376.3 |
| | | | 0.95 | 543.9 | 43.7 | 397.9 | 529.0 | 545.6 | 545.5 | 473.8 |
| 100 | 1.1125 | 1.6273 | 0.05 | 122.5 | 17.9 | 48.6 | 76.0 | 146.8 | 93.5 | 31.7 |
| | | | 0.1 | 145.5 | 18.7 | 54.9 | 88.4 | 177.6 | 117.4 | 37.0 |
| | | | 0.5 | 259.8 | 22.7 | 91.6 | 163.3 | 288.9 | 247.9 | 69.2 |
| | | | 0.9 | 325.3 | 29.5 | 175.0 | 293.6 | 327.0 | 324.8 | 144.3 |
| | | | 0.95 | 327.7 | 32.3 | 212.5 | 317.0 | 328.2 | 327.6 | 178.4 |
| 500 | 1.0596 | 1.0149 | 0.05 | 159.2 | 19.2 | 61.5 | 100.8 | 140.8 | 89.1 | 31.2 |
| | | | 0.1 | 168.9 | 19.7 | 65.4 | 108.2 | 152.3 | 97.4 | 33.3 |
| | | | 0.5 | 196.4 | 21.6 | 82.7 | 139.3 | 188.9 | 132.3 | 42.5 |
| | | | 0.9 | 204.5 | 23.9 | 106.7 | 174.8 | 204.1 | 171.2 | 55.4 |
| | | | 0.95 | 204.8 | 24.7 | 115.0 | 184.2 | 204.6 | 181.2 | 60.0 |
| | $\lambda = 0.5$ | | | | | | | | | |
| 50 | 1.1936 | 1.5567 | 0.05 | 123.9 | 18.9 | 60.1 | 87.6 | 146.8 | 115.0 | 41.7 |
| | | | 0.1 | 146.6 | 20.7 | 69.8 | 103.0 | 176.2 | 148.9 | 52.6 |
| | | | 0.5 | 256.0 | 30.7 | 126.4 | 191.2 | 282.8 | 277.7 | 127.0 |
| | | | 0.9 | 319.3 | 50.6 | 241.2 | 306.4 | 321.0 | 320.8 | 271.4 |
| | | | 0.95 | 321.7 | 59.6 | 280.0 | 318.0 | 322.2 | 322.1 | 303.1 |
| 100 | 1.1485 | 1.1905 | 0.05 | 141.1 | 20.3 | 67.8 | 99.5 | 156.9 | 112.1 | 41.7 |
| | | | 0.1 | 158.0 | 21.8 | 75.7 | 111.8 | 177.4 | 133.2 | 48.8 |
| | | | 0.5 | 220.1 | 28.8 | 114.9 | 169.9 | 231.9 | 214.3 | 87.5 |
| | | | 0.9 | 245.2 | 40.2 | 177.2 | 233.8 | 245.8 | 245.1 | 154.1 |
| | | | 0.95 | 246.1 | 44.7 | 198.0 | 242.3 | 246.2 | 246.0 | 177.0 |
| 500 | 1.0935 | 0.9320 | 0.05 | 168.2 | 23.8 | 86.4 | 126.0 | 155.4 | 113.0 | 43.6 |
| | | | 0.1 | 173.9 | 24.6 | 91.0 | 132.3 | 163.2 | 120.8 | 46.7 |
| | | | 0.5 | 188.5 | 28.0 | 109.3 | 155.5 | 184.6 | 149.4 | 59.6 |
| | | | 0.9 | 192.5 | 32.3 | 131.1 | 177.2 | 192.3 | 174.8 | 76.2 |
| | | | 0.95 | 192.6 | 33.7 | 137.8 | 182.3 | 192.6 | 180.4 | 81.7 |

# 5. Case study

To demonstrate the practical applicability of the proposed charting scheme, we analyze the widely studied earthquake dataset that records the occurrence times of earthquakes with magnitude 1.0 or greater preceding the eruption of Mount St. Helens in Washington State after January 1, 1978. This dataset was first reported by Santiago and Smith (2013) and subsequently used to monitor the exponential parameter via a Shewhart exponential chart. The corresponding TBE (earthquakes) is reported in Kumar (2022).

The data exhibit a noticeable shift in the TBE sequence after the 66th observation. Although Shewhart charts are effective for detecting large and abrupt process changes, early identification of seismic precursors is particularly important for mitigating potential loss of life and property. In practice, many foreshocks are small and may remain undetected when traditional monitoring schemes are used. Therefore, an EWMA chart is more appropriate in this context because it accumulates small deviations over time and is capable of detecting gradual shifts at an earlier stage. As the timely detection of a decrease in the MTBE is more critical than identifying an increase, the $\text{ExpEWMA}_{\text{Det}}$ chart is employed to analyze the given data.

The first 50 TBEs are considered Phase I observations and are used to estimate the exponential parameter, yielding $\hat{\theta} = 290.0312$ hours. The proposed $\text{ExpEWMA}_{\text{Det}}$ chart is then implemented with parameters $\tau_0 = 200, \pi = 0.90$, and $p = 0.90$. For comparison purposes, a traditional ExpEWMA chart adjusted for $P[\text{CARL}_{\text{in}} > \tau_0] = 0.90$ is also constructed. The resulting control limits for both monitoring schemes are presented in Figure 2. The statistic $W_t^+$ is plotted as a solid black line with circular markers, whereas $W_t^-$ is plotted as a solid red line with circular markers. Black circular markers represent points where both EWMA statistics coincide, while red circular markers indicate OOC signals.

The proposed chart generates its first signal at the 60th observation and subsequently at the 74th, 75th, 76th, and 77th observations. In contrast, the adjusted EWMA chart signals only at the final three observations. Kumar (2025) considered the ARL-biasedness issue in the design of a Shewhart chart and reported the first signal at the 67th observation for a chart constructed to satisfy $P(CARL_{in} > \tau_0) = 0.90$ with $\pi = 0.90$. These results demonstrate that the proposed $\text{ExpEWMA}_{\text{Det}}$ chart detects the process shift earlier than the Shewhart chart due to its ability to accumulate small changes over time and also provides faster detection compared with the adjusted EWMA chart.

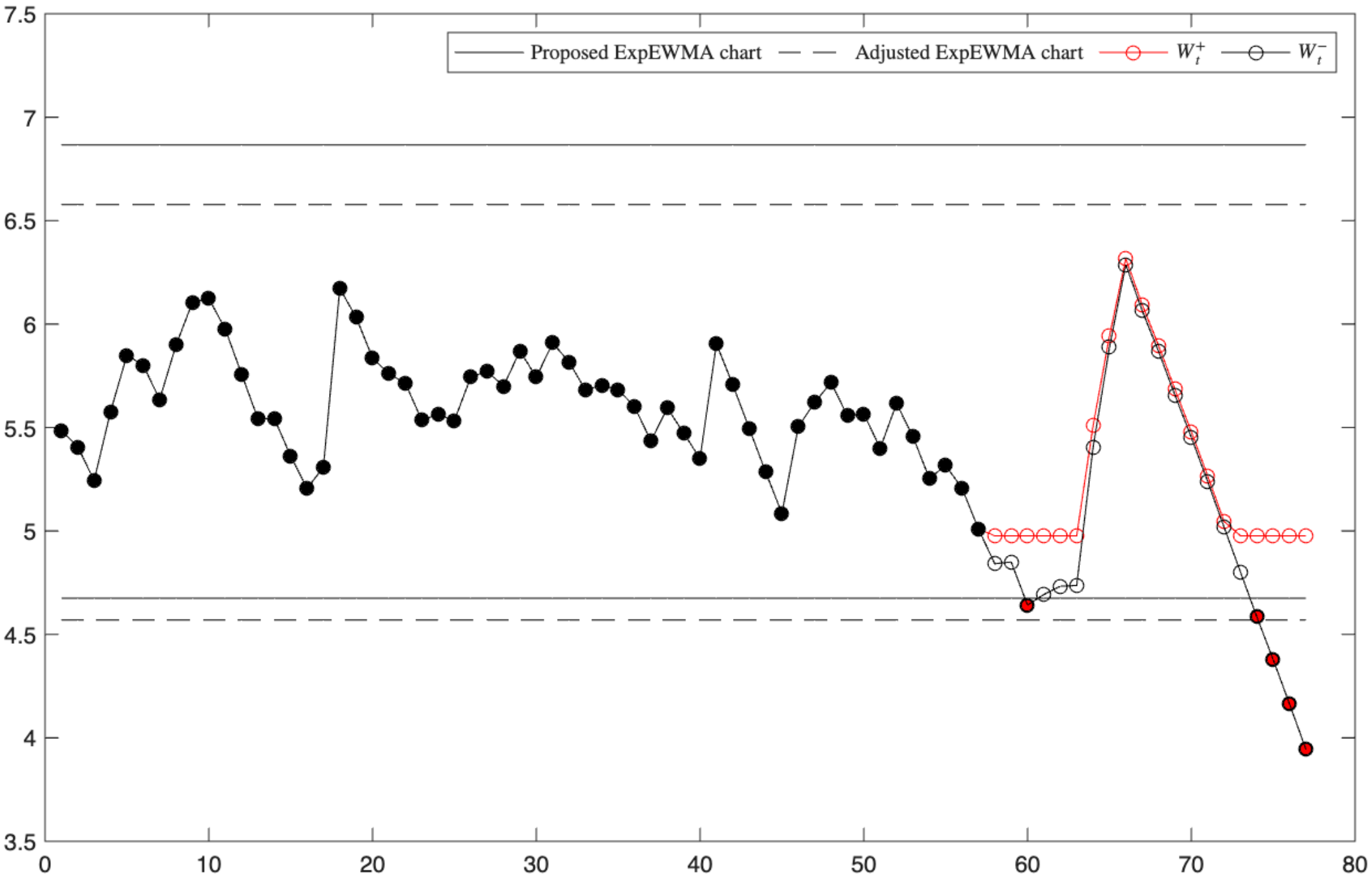

Figure 2. The Control limits of the proposed $\text{ExpEWMA}_{\text{Det}}$ chart for $\tau_0 = 200$, $\epsilon = 0, p = 0.90, \pi = 0.90$, $m = 50$ (solid lines) and the adjusted ExpEWMA chart for $\tau_0 = 200$, $\epsilon = 0, p = 0.90$ (dashed lines) for the Santiago and Smith (2013) data about the recorded time intervals (in hours) between consecutive earthquakes of magnitude1.0 or higher in the Mount St. Helens region of the Washington State, after January 1,1978.

# 6. Conclusions

In this paper, we consider the exponential EWMA chart for bilateral monitoring of shifts in both directions. The paper reveals that ARL-bias can be eliminated from ExpEWMA chart when parameter is known. However, when the parameter is unknown, the ARL-unbiasedness is not achievable due to uncertainty in parameter estimation.

Due to the seriousness and consequences of delayed detection when the process deteriorates, we incorporate this aspect in designing the $\text{ExpEWMA}_{\text{Det}}$ chart to ensure that signals from a deteriorating process are detected before false alarms occur with a high probability. The IC performance is also adjusted so that $\text{CARL}_{\text{in}}$ exceeds a threshold with high probability, thereby reducing excessive false alarms. The study suggests that the proposed chart performs better than the traditional ARL-biased chart by detecting process deterioration earlier than the occurrence of false alarms.

The IC and OOC performance studies show that neither chart is uniformly superior in all situations. However, the results highlight that, under parameter estimation, controlling only the IC performance is insufficient to fully understand chart behaviour, as uncertainty also affects OOC performance and should be carefully examined.

On the one hand, adjusting the ExpEWMA control limits based on the proposed criteria ensures, with high probability, that the $\text{CARL}_{\text{in}}$ exceeds a specified threshold and that $\text{CARL}_{\text{in}} > \text{CARL}_{\text{out}}$ under deterioration shifts. On the other hand, the resulting wider control limits raise concerns regarding OOC performance, especially for smaller phase I sample sizes. This behaviour is common across control charts with estimated parameters. Therefore, practitioners must make an informed trade-off between IC performance and OOC detection efficiency. Overall, the study suggests that the $\text{ExpEWMA}_{\text{Det}}$ chart is particularly useful in applications where shifts in both directions are of interest, but where detecting decreases in MTBE is more critical than detecting increases.

Acknowledgements

# Appendices

## A.1. **Computation of ARL**

The ARL metric of one-sided EWMA charts is obtained using the Markov chain approach. Assuming a discrete-time Markov chain with $N$ transient states. Now we assume that the control limits are $H^+ = \zeta h^+ \theta_0$ and $H^- = \zeta h^- \theta_0$.

For the upper-sided exponential EWMA chart, we divide the interval between the reflecting boundary $B^+$ and the control limit $H^+$ into $N$ sub-intervals, each with width $D^+ = \frac{H^+ - B^+}{N} = \zeta \theta_0 \, d^+$ with $d^+ = \frac{h^+ - b^+}{N}$. The statistic $W_t^+$ is said to be in transient state $j$ at time $t$ if $M_j^+ - \frac{D^+}{2} < W_t^+ \leq M_j^+ + \frac{D^+}{2}$, where $M_j^+ = B^+ + \left(j - \frac{1}{2}\right) D^+ = \zeta \theta_0 m_j^+$, with $m_j^+ = b^+ + \left(j - \frac{1}{2}\right) d^+$ ($j = 1,2, \ldots, N$) represents the midpoint of the j-th sub-interval. The statistic $W_t^+$ is in the absorbing state if $W_t^+$ lies outside the control limits. The transient transition probability $p_{i,j}^+$ is defined as

$$p_{ij}^+ = \begin{cases} P\left[W_t^+ < M_1^+ + \dfrac{d^+}{2} \middle| W_{t-1}^+ = M_i^+\right]; & \text{for } j = 1 \\ P\left[M_j^+ - \dfrac{D^+}{2} < W_t^+ < M_j^+ + \dfrac{D^+}{2} \middle| W_{t-1}^+ = M_i^+\right]; & \text{for } j = 2,3, \ldots, N \end{cases}$$

$$p_{ij}^{+} = \begin{cases} P\left[X_t < \dfrac{M_1^{+} + \dfrac{d^{+}}{2} - (1-\lambda)M_i^{+}}{\lambda}\right]; & \text{for } j = 1 \\ P\left[\dfrac{M_j^{+} - \dfrac{d^{+}}{2} - (1-\lambda)M_i^{+}}{\lambda} < X_t < \dfrac{M_j^{+} + \dfrac{d^{+}}{2} - (1-\lambda)M_i^{+}}{\lambda}\right]; & \text{for } j = 2,3,\ldots,N \end{cases}$$

Now we assume that the $X$ follows an exponential distribution with mean $\theta_1 = \delta\theta_0$, then we have

$$p_{ij}^{+} = \begin{cases} 1 - \exp\left(-\zeta \dfrac{b^{+} + \dfrac{d^{+}}{2} - (1-\lambda)m_j^{+}}{\delta\lambda}\right); & \text{for } j = 1 \\ \exp\left(-\zeta \dfrac{m_j^{+} - \dfrac{d^{+}}{2} - (1-\lambda)m_i^{+}}{\delta\lambda}\right) - \exp\left(-\zeta \dfrac{m_j^{+} + \dfrac{d^{+}}{2} - (1-\lambda)m_i^{+}}{\delta\lambda}\right); & \text{for } j = 2,\ldots,N \end{cases}$$

Let us define, $x_{1j} = \frac{b^{+} + \frac{d^{+}}{2} - (1-\lambda)m_j^{+}}{\delta\lambda}$ and $x_{ij} = \frac{m_j^{+} - \frac{d^{+}}{2} - (1-\lambda)m_i^{+}}{\delta\lambda}$, $y_{ij} = \frac{m_j^{+} + \frac{d^{+}}{2} - (1-\lambda)m_i^{+}}{\delta\lambda}$, then

$$p_{ij}^{+} = \begin{cases} 1 - \exp\left(-\zeta \frac{x_{1j}}{\delta}\right); & \text{for } j = 1 \\ \exp\left(-\zeta \frac{x_{ij}}{\delta}\right) - \exp\left(-\zeta \frac{y_{ij}}{\delta}\right); & \text{for } j = 2,\ldots,N \end{cases} \tag{A1}$$

Similarly, the transient transition probability $p_{ij}^{-}$ for the lower-sided exponential EWMA chart can be calculated:

$$p_{ij}^{-} = \begin{cases} \exp\left(-\zeta \frac{u_{1j}}{\delta}\right); & \text{for } j = 1 \\ \exp\left(-\zeta \frac{u_{ij}}{\delta}\right) - \exp\left(-\zeta \frac{z_{ij}}{\delta}\right); & \text{for } j = 2,\ldots,N \end{cases} \tag{A2}$$

where, $u_{1j} = \frac{b^{-} - \frac{d^{-}}{2} - (1-\lambda)m_j^{-}}{\lambda}$, $u_{ij} = \frac{m_j^{-} - \frac{d^{-}}{2} - (1-\lambda)m_i^{-}}{\lambda}$ and $z_{ij} = \frac{m_j^{-} + \frac{d^{-}}{2} - (1-\lambda)m_i^{-}}{\lambda}$

$$\frac{1}{ARL(\delta,\zeta,\gamma)} = \frac{1}{ARL^{+}(\delta,\zeta,\gamma)} + \frac{1}{ARL^{-}(\delta,\zeta,\gamma)} \tag{A3}$$

where,

$$ARL^{+}(\delta,\zeta,\gamma) = \boldsymbol{\nu}(\boldsymbol{I} - \boldsymbol{Q}^{+})^{-1}\boldsymbol{O} \text{ and } ARL^{-}(\delta,\zeta,\gamma) = \boldsymbol{\nu}(\boldsymbol{I} - \boldsymbol{Q}^{-})^{-1}\boldsymbol{O} \tag{A4}$$

The $\boldsymbol{Q}^+ = \left[p_{ij}^+\right]$ and $\boldsymbol{Q}^- = \left[p_{ij}^-\right]$ are the $N \times N$ transition probability matrices (TPM) to calculate $ARL^+$ and $ARL^-$, respectively.

The ARL values for the charts discussed in different context in this paper can be computed by manipulating appropriately in the equations for given $H^+$ and $H^-$.

## Existing ARL-biased (equal-tails) ExpEWMA chart

For the standard equal-tails ExpEWMA chart, we have $\zeta = 1$ and $\gamma = 1$. Thus, the ARL can be written only as a function of $\delta$ for given $h^+$ and $h^-$ and $\tau_0$ as follows.

$$\frac{1}{ARL(\delta)} = \frac{1}{ARL^+(\delta)} + \frac{1}{ARL^-(\delta)} \tag{A5}$$

with

$$ARL^+(\delta) = \boldsymbol{\nu}(\boldsymbol{I} - \boldsymbol{Q}_\mathbf{1}^+)^{-1}\boldsymbol{O} \text{ and } ARL^-(\delta, \zeta, \gamma) = \boldsymbol{\nu}(\boldsymbol{I} - \boldsymbol{Q}_\mathbf{2}^-)^{-1}\boldsymbol{O} \tag{A6}$$

where, $Q_1^+$ and $Q_2^+$ are obtained form $p_{i,j}^+$ and $p_{i,j}^-$ by setting $\zeta = 1$ and $\gamma = 1$, and obtaining $h^+$ and $h^-$ from

$$h^+ = \{h^+ : ARL^+(1) = 2\tau_0\} \text{ and } h^- = \{h^- : ARL^-(1) = 2\tau_0\} \tag{A7}$$

## ARL-unbiased ExpEWMA chart

For ARL-unbiased ExpEWMA chart, the constants $(\zeta, \gamma)$ are determined so that $\text{ARL}_{\text{in}} = \tau_0$ and the ARL function achieves its maximum at $\delta = 1$. These conditions also satisfy conditions in Equation (8). Once we obtain $(\zeta, \gamma)$, we can compute the ARL in Equation (A3), by first computing the matrices $Q^+$ and $Q^-$ using $p_{ij}^+$ and $p_{ij}^-$ in Equations (A1) and (A2).

## Derivative of ARL with respect to $\boldsymbol{L}$

Let us write the transition probabilities $p_{ij}^+$ and $p_{ij}^-$ and hence, the ARL as a function of L, by assuming $M = \zeta/\delta$

$$\frac{d}{dL}ARL^+(L) = \boldsymbol{\nu}(\boldsymbol{I} - \boldsymbol{Q}^+)^{-1}\left(-\frac{\boldsymbol{d}}{\boldsymbol{dL}}\boldsymbol{Q}^+\right)(\boldsymbol{I} - \boldsymbol{Q}^+)^{-1}\boldsymbol{O} \text{ and}$$

$$\frac{d}{dL}ARL^-(L) = \boldsymbol{\nu}(\boldsymbol{I} - \boldsymbol{Q}^-)^{-1}\left(-\frac{\boldsymbol{d}}{\boldsymbol{dL}}\boldsymbol{Q}^-\right)(\boldsymbol{I} - \boldsymbol{Q}^-)^{-1}\boldsymbol{O}$$

$$\frac{d}{dL}ARL = ARL^2 \left( \frac{\frac{d}{dL}ARL^+(L)}{\left(ARL^+(L)\right)^2} + \frac{\frac{d}{dL}ARL^-(L)}{\left(ARL^-(L)\right)^2} \right)$$

$$\frac{d}{dL}p_{ij}^+ = \begin{cases} x_{1j}\exp\left(-Lx_{1j}\right); & \text{for } j = 1 \\ x_{ij}\exp\left(-Lx_{ij}\right) - y_{ij}\exp\left(-Ly_{ij}\right); & \text{for } j = 2, \ldots, N \end{cases}$$

Similarly, for the lower-sided exponential EWMA chart:

$$\frac{d}{dL}p_{ij}^- = \begin{cases} u_{1j}\exp\left(-Lu_{1j}\right); & \text{for } j = 1 \\ u_{ij}\exp\left(-Lu_{ij}\right) - z_{ij}\exp\left(-Lz_{ij}\right); & \text{for } j = 2, \ldots, N \end{cases}$$

Using the above derivative probabilities, we can obtain $L$ so that $\frac{d}{dL}ARL(1, L, \gamma) = 0$.

## ExpEWMA chart with estimated limits

If the process parameter is estimated by the MVUE $\hat{\theta}_0 = \frac{T}{m}$, where $T = \sum y_i$, the sum of $m$ phase I observations $y_1, \ldots, y_m$. Define, $v = \frac{2T}{\theta_0}$, that follows a chi-square distribution with $2m$ degrees of freedom. Thus, the conditional transition probabilities $\hat{p}_{ij}^+$ and $\hat{p}_{ij}^-$ for the upper-sided control chart can be obtained from $p_{ij}^+$ and $p_{ij}^-$ by replacing $\zeta$ by $\frac{\zeta v}{2m}$ and then we can compute the ARL using Equations (A3) and (A4) for given $\zeta, \gamma$ and $\tau_0$.

## B. Proof of Theorem 1

For fixed $\lambda, H^+, H^-$ or in turn, $\lambda, \zeta, \gamma$, if the chart has design constant $\zeta < L_{\max}(\gamma)$, it will result in a larger $\text{ARL}_{\text{out}}$ compared to $\text{ARL}_{\text{in}}$ for some $\delta < 1$. Conversely, when the chart has the design constant $\zeta > L_{\max}(\gamma)$, it will produce a larger $\text{ARL}_{\text{out}}$ compared to $\text{ARL}_{\text{in}}$ for some $\delta > 1$ and all $\zeta < 1$. For $\zeta = L_{\max}(\gamma)$, the $\text{ARL}_{\text{out}} < \text{ARL}_{\text{in}}$ for each $\delta \neq 1$.

From the expression of the ARL function, we can have

$$\text{ARL}(\delta, \zeta, \gamma) = \text{ARL}\left(1, \frac{\zeta}{\delta}, \gamma\right) = \text{ARL}\left(\frac{\delta}{\zeta}, 1, \gamma\right)$$

Suppose $\zeta > L_{\max}$ and consider the ARL for $1 < \delta < \frac{\zeta}{L_{\max}}$, we have

$$ARL(\delta, \zeta, \gamma) = ARL\left(\delta\frac{L_{\max}}{\zeta}, L_{\max}, \gamma\right) = ARL(\delta', L_{\max}, \gamma)$$

where $\frac{L_{\max}}{\zeta} < \delta' < 1$. Because the ARL function $ARL(L_{\max}, \delta')$ of the chart with $\zeta = L_{\max}$ is maximized at $\delta' = 1$ and decreasing in $1 < \delta' < \frac{L_{\max}}{\zeta}$. Therefore,

$$\mathrm{ARL}(\delta', L_{\max}, \gamma) > \mathrm{ARL}\left(\frac{L_{\max}}{\zeta}, L_{\max}, \gamma\right)$$

Thus,

$$\mathrm{ARL}(\delta, \zeta, \gamma) > \mathrm{ARL}\left(\frac{L_{\max}}{\zeta}, L_{\max}, \gamma\right) = \mathrm{ARL}(1, \zeta, \gamma); \; 1 < \delta < \frac{\zeta}{L_{\max}}$$

which implies that the $\mathrm{ARL}_{\mathrm{out}}$ values are larger than the $\mathrm{ARL}_{\mathrm{in}}$ for $1 < \delta < \frac{\zeta}{L_{\max}}$. Thus, the chart is ARL-biased for some shifts in process improvement. It can be easily shown that $\mathrm{ARL}(\delta, \zeta, \gamma) < \mathrm{ARL}(1, \zeta, \gamma)$ for $\frac{\zeta}{L_{\max}} < \delta$ and $\delta < 1$. Following the same argument, it can be shown that for $\zeta < L_{\max}$, $\mathrm{ARL}_{\mathrm{out}} > \mathrm{ARL}_{\mathrm{in}}$ for some $\frac{\zeta}{L_{\max}} < \delta < 1$ (process deterioration).

## C. Proof of Theorem 2

The CDF of CARL is

$$G(z) = P[CARL(\delta, \zeta, \gamma, v) \leq z]$$

Since, $CARL(\delta, \zeta, \gamma, v)$ is a function of $v$ for given $\zeta, \gamma$ and $\delta$ and reaches its maximum at $2m\delta L_{\max}(\gamma)/\zeta$, we can find two values of $v$ such that $CARL(\delta, \zeta, \gamma, c_1) = CARL(\delta, \zeta, \gamma, c_2) = z$. Thus, we have

$$\begin{aligned} G(z) = P[v \in (0, c_1) \cup (c_2, \infty)] &= P[v < c_1] + P[v > c_2] \\ &= 1 + F_{\chi^2_{2m}}(c_1) - F_{\chi^2_{2m}}(c_2) \end{aligned}$$